\documentclass[%
 reprint,
superscriptaddress,
 amsmath,amssymb,
 aps,
]{revtex4-2}

\usepackage{amsmath}
\usepackage{xcolor}
\usepackage{comment}
\usepackage{bbm}
\usepackage{mathrsfs}
\usepackage{comment}
\usepackage{amssymb}
\usepackage{graphicx}
\usepackage{subfigure}

\usepackage[colorlinks,
            linkcolor=blue,
            anchorcolor=blue,
            citecolor=blue]{hyperref}
\newtheorem{theorem}{Theorem}

\allowdisplaybreaks[4]
\def\ra{\rangle}
\def\la{\langle}

\usepackage{graphicx}
\usepackage{dcolumn}
\usepackage{bm}

\begin{document}

\title{Improved Entropic Uncertainty Relations with Quantum Memory for Angular-Momentum Measurements}

\author{Qing-Hua Zhang}
\email[]{qhzhang@csust.edu.cn}
\affiliation{School of Mathematics and Statistics, Changsha University of Science and Technology, Changsha 410114, China}
\affiliation{Hunan Provincial Key Laboratory of Mathematical Modeling and Analysis in Engineering, Changsha University of Science and Technology, Changsha 410114, China}

\author{Cong Xu}
\email[]{2230501028@cnu.edu.cn}
\affiliation{School of Mathematics, Zhengzhou University of Aeronautics, Zhengzhou, Henan 450046, China}

\author{Jing-Feng Wu}
\affiliation{School of Mathematics and Big Data, Jining University, Qufu 273155, China}
\author{Shao-Ming Fei}
\affiliation{School of Mathematical Sciences, Capital Normal University,
Beijing 100048, China}


\begin{abstract} Entropic uncertainty relations characterize the fundamental limitation on the simultaneous prediction of incompatible quantum measurements. In this work, we investigate quantum-memory-assisted entropic uncertainty relations satisfied by the three angular momentum measurements in a spin-\(1/2\) system. We derive an improved lower bound for the total conditional uncertainty in the presence of a single quantum memory. We further extend the result to a distributed-memory scenario in which the three measurement outcomes are conditioned on three distinct quantum memories. We compare the proposed bounds with several existing multipartite quantum-memory-assisted entropic uncertainty relations and show that, in the three-Pauli-measurement setting, our bounds are not weaker than the corresponding ones. The tightness and validity of the bounds are illustrated by a generalized Bell state, a generalized GHZ state, and numerical tests with randomly generated two-qubit and four-qubit states.
\end{abstract}

\maketitle



\section{Introduction}

Entropic uncertainty relations provide a quantitative way to describe the intrinsic limitation on predicting the outcomes of incompatible quantum measurements. Compared with variance-based uncertainty relations, the entropic formulation is independent of the particular scale of the observables and is directly related to the information contained in measurement outcomes. Therefore, entropic uncertainty relations have played important roles in quantum information processes such as quantum key distribution~\cite{koashi2009simple}, quantum cryptography~\cite{dupuis2014entanglement,konig2012unconditional}, quantum randomness~\cite{vallone2014quantum}, entanglement detection~\cite{berta2014entanglement,huang2010entanglement,hu2012quantum}, EPR steering~\cite{sun2018demonstration,schneeloch2013einstein} and quantum metrology~\cite{giovannetti2011advances}.

For finite-dimensional quantum systems, Deutsch first introduced an
entropic uncertainty relation in terms of the Shannon entropy~\cite{deutsch1983uncertainty}, which was later improved by Kraus~\cite{kraus1987complementary} and by Maassen and Uffink~\cite{maassen1988generalized}. For two measurements \(M_1\) and \(M_2\), the Maassen-Uffink relation is given by
\begin{equation}
H(M_1)+H(M_2)\geq -\log_2 c,
\end{equation}
where
$c=\max_{j,k}|\langle \psi_j|\phi_k\rangle|^2$ measures the maximum overlap between the two projective measurement bases $|\phi_k\rangle$ and $|\psi_j\rangle$. This relation shows that the uncertainty lower bound is determined by the complementarity of the measured observables. Later, entropic uncertainty relations were extended to multiple measurements and strengthened in various forms~\cite{sanchezruiz1995improved,sanchez1993entropic,Ma2017Experimental,coles2017entropic,PhysRevA.83.062338,chen2018improved,liu2015entropic,xiao2016strong,WANG2024138876,WANG2024129364}.

A major development is the introduction of the quantum memory into the entropic uncertainty relations. When the measured system \(A\) is correlated with a quantum memory \(B\), the observer holding \(B\) may reduce the uncertainty about the measurement outcomes of \(A\). Renes \textit{et al.}~\cite{renes2009conjectured} and Berta \textit{et al.}~\cite{berta2010uncertainty} derived the quantum-memory-assisted entropic uncertainty relation,
\begin{equation}
H(M_1|B)+H(M_2|B)\geq -\log_2 c+S(A|B).
\end{equation}
Here \(S(A|B)=S(\rho_{AB})-S(\rho_B)\) is the conditional von Neumann
entropy, with \(S(\rho)=-\operatorname{Tr}(\rho\log_2\rho)\). The
quantity \(H(M|B)\) denotes the conditional entropy of the measurement
outcome after measuring \(M\) on system \(A\), conditioned on the memory
\(B\). This result reveals how quantum correlations modify the uncertainty bound. Since then, many tighter bounds have been obtained by using mutual information, Holevo quantities and other correlation measures~\cite{pati2012quantum,coles2014improved,adabi2016tightening,zhang2015entropic,hu2013competition,ming2020improved,xie2021optimized,dolatkhah2020tightening,dolatkhah2022tripartite}. In addition to the single-memory case, uncertainty relations with different quantum memories have also been studied. For two measurements conditioned on two different memories \(B\) and \(C\), one has the following relation~\cite{renes2009conjectured,berta2010uncertainty},
\begin{equation}
H(M_1|B)+H(M_2|C)\geq -\log_2 c.
\end{equation}

Further improvements have also been developed in multipartite
settings with different quantum memories. Ming \textit{et al.}
improved the tripartite quantum memory assisted entropic uncertainty relations (QMA-EURs) by incorporating the Holevo
quantity and mutual information~\cite{ming2020improved}.
Wu \textit{et al.} derived tighter generalized entropic uncertainty
relations for multiple observables in multipartite systems and
established a multi-memory bound in which different measurement
outcomes are guessed by different quantum memories~\cite{wu2022tighter}.
Zhang and Fei further generalized such multipartite QMA-EURs to
multiple measurement settings and proposed complementary bounds
depending on complementarity, conditional entropies, Holevo quantities
and mutual information~\cite{zhang2023entropic}. More recently,
Xu \textit{et al.} optimized multipartite QMA-EURs for \(m\) measurements
with \(n\) quantum memories, and Zhang \textit{et al.} obtained tighter
bounds for complete sets of mutually unbiased bases in the presence of
quantum memories~\cite{XU2025130570,Zhang2026Tighter}. Related
multipartite uncertainty relations and their refinements were also
investigated in Ref.~\cite{PhysRevA.98.032329}. On the experimental
side, generalized multipartite entropic uncertainty relations have been
tested using four-photon entangled states with controllable decoherence,
demonstrating the improvement of the multipartite bound and its
potential application to quantum key distribution~\cite{Wang2024Experimental}.

In this work, we focus on a spin-\(1/2\) system and consider the three angular momenta,
$J_x=\frac{\hbar}{2}\sigma_x$,
$J_y=\frac{\hbar}{2}\sigma_y$ and
$J_z=\frac{\hbar}{2}\sigma_z$, where $\sigma_x$, $\sigma_y$ and $\sigma_z$ are the standard Pauli matrices. The eigenbases of the three Pauli operators are mutually unbiased. Based on the state-dependent uncertainty relation for three Pauli operators, we derive two improved quantum-memory-assisted entropic uncertainty relations.

The rest of this paper is organized as follows. In Sec.~\ref{sec:main_results}, we present the main uncertainty relations for the three angular momenta with quantum memories. We first derive an improved lower bound for the single-memory case and then extend the result to the distributed-memory case with three distinct quantum memories. In Sec.~\ref{sec:comparison}, we compare the proposed bounds with the related multipartite QMA-EURs in Refs.~\cite{wu2022tighter,zhang2023entropic,XU2025130570,Zhang2026Tighter}, and show that the present bounds are not weaker than the corresponding previous ones in the three-Pauli-measurement setting. In Sec.~\ref{sec:examples}, we analyze a generalized Bell state, a generalized GHZ state, and randomly generated two-qubit and four-qubit states to illustrate the tightness and validity of the derived bounds. Conclusions and discussions are given in Sec.~\ref{sec:conclusion}.

\section{Main results}\label{sec:main_results}

Let $\rho_{AB}$ be an arbitrary bipartite state on Hilbert space
$\mathcal{H}_A\otimes\mathcal{H}_B$, where $\dim\mathcal{H}_A=2$.
Denote $\rho_A=\operatorname{Tr}_B(\rho_{AB})$ and
$\rho_B=\operatorname{Tr}_A(\rho_{AB})$ the reduced states of subsystems $A$ and $B$, respectively.
For \(\alpha=x,y,z\), let
\[
\Pi_\alpha^s=|s_\alpha\rangle\langle s_\alpha|,
\qquad s=\pm,
\]
be the two projectors corresponding to the eigenstates
\(|s_\alpha\rangle\) of \(\sigma_\alpha\).
After measuring $J_\alpha$ on system $A$, the conditional entropy of the measurement outcome is
\begin{equation}
H(J_\alpha|B)=S(\rho_{J_\alpha B})-S(\rho_B),
\end{equation}
where the postmeasurement state $\rho_{J_\alpha B}$ is
\begin{equation}
\rho_{J_\alpha B}
=\sum_{s=\pm}
|s_\alpha\rangle\langle s_\alpha|
\otimes
\operatorname{Tr}_A
\left[
(\Pi_\alpha^s\otimes \mathbbm{1}_B)\rho_{AB}
\right],
\end{equation}
with $\mathbbm{1}_{B} $ being  the identity operator on system $B$ and $S(\rho)=-\operatorname{Tr}(\rho\log_2\rho)$ being the von Neumann entropy.
The logarithms are taken to base $2$.

For each outcome $s=\pm$, we define
\begin{equation}
p_{\alpha s}
=
\operatorname{Tr}
\left[
(\Pi_\alpha^s\otimes \mathbbm{1}_B)\rho_{AB}
\right]
\end{equation}
and
\begin{equation}
\rho_{B|\alpha s}
=
\frac{
\operatorname{Tr}_A[
(\Pi_\alpha^s\otimes \mathbbm{1}_B)\rho_{AB}
]
}{
p_{\alpha s}
}.
\end{equation}
The Holevo information between the outcome of the measurement $J_\alpha$ and the memory $B$ is
\begin{equation}
I(J_\alpha:B)
=
S(\rho_B)
-
\sum_{s=\pm}p_{\alpha s}S(\rho_{B|\alpha s}).
\end{equation}

For a fixed measurement $J_\alpha$, the postmeasurement state $\rho_{J_\alpha B}$ is classical on the measurement outcome register.
Therefore,
\begin{equation}
S(\rho_{J_\alpha B})
=
H(J_\alpha)
+
\sum_{s=\pm}p_{\alpha s}S(\rho_{B|\alpha s}),
\end{equation}
where $H(J_\alpha)$ is the Shannon entropy of the outcome distribution of $J_\alpha$.
Thus
\begin{align}
H(J_\alpha|B)
&=
S(\rho_{J_\alpha B})-S(\rho_B)  \nonumber\\
&=
H(J_\alpha)
-
\left[
S(\rho_B)-\sum_{s=\pm}p_{\alpha s}S(\rho_{B|\alpha s})
\right]  \nonumber\\
&=
H(J_\alpha)-I(J_\alpha:B).
\end{align}
Summing over $\alpha=x,y,z$, one obtains the following identity:
\begin{equation}
\sum_{\alpha=x,y,z}H(J_\alpha|B)
=
\sum_{\alpha=x,y,z}H(J_\alpha)
-
\sum_{\alpha=x,y,z}I(J_\alpha:B).
\label{main-uncertainty}
\end{equation}

\begin{theorem}
For any bipartite state $\rho_{AB}$ of a spin-$1/2$ system $A$ and a quantum memory $B$, the total conditional uncertainty of the three angular momenta $J_x$, $J_y$ and $J_z$ satisfies
\begin{equation}
\sum_{\alpha=x,y,z}H(J_\alpha|B)
\geq
\frac{3}{2}[1+S(A|B)]+\max \left\{0,\delta \right\},
\label{eq:main-bound}
\end{equation}
where $\delta = \frac{1}{2}-\frac{1}{2}S(A)+\frac{3}{2}I(A:B)-\sum_{\alpha=x,y,z}I(J_\alpha:B)$, with \(S(A)=S(\rho_A)\),
\(I(A:B)=S(\rho_A)+S(\rho_B)-S(\rho_{AB})\), and
\(S(A|B)=S(\rho_{AB})-S(\rho_B)\).
\end{theorem}

{\textit{Proof.}}
For any qubit state $\rho_A$, the three angular-momentum operators obey the following state-dependent entropic uncertainty relation~\cite{PhysRevA.83.062338},
\begin{equation}\label{eq:pauli-three}
H(J_x)+H(J_y)+H(J_z)\geq 2+S(A).
\end{equation}
Substituting inequality~\eqref{eq:pauli-three} into the identity~\eqref{main-uncertainty}, we have
\begin{equation}
\sum_{\alpha=x,y,z}H(J_\alpha|B)
\geq
2+S(A)
-
\sum_{\alpha=x,y,z}I(J_\alpha:B).
\label{eq:pauli-three-memory}
\end{equation}

Since the eigenbases of any two distinct Pauli operators are mutually unbiased, one has~\cite{renes2009conjectured,berta2010uncertainty}
\begin{equation}
H(J_\alpha|B)+H(J_\beta|B)
\geq
1+S(A|B),
\qquad \alpha\neq \beta .
\end{equation}
Applying this inequality to the three pairs $(x,y)$, $(y,z)$ and $(z,x)$, and then adding the resulting inequalities, we obtain
\begin{equation}
\label{eq:pairwise-bound}
2\sum_{\alpha=x,y,z}H(J_\alpha|B)
\geq
3[1+S(A|B)],
\end{equation}
where equality is attained, for example, when \(A\) and \(B\) are maximally entangled. In this case \(S(A|B)=-1\), and Bob can perfectly predict the outcomes of all three Pauli measurements on \(A\), so that
\[
H(J_x|B)=H(J_y|B)=H(J_z|B)=0.
\]

Combining~\eqref{eq:pauli-three-memory} and~\eqref{eq:pairwise-bound}, we obtain
\begin{equation}
\sum_{\alpha=x,y,z}H(J_\alpha|B)
\geq
\frac{3}{2}[1+S(A|B)]+\max \left\{0,\delta \right\},
\end{equation}
where $\delta = \frac{1}{2}-\frac{1}{2}S(A)+\frac{3}{2}I(A:B)-\sum_{\alpha=x,y,z}I(J_\alpha:B)$. $\Box$

For a two-qubit pure state \(\rho_{AB}=|\psi\rangle\langle\psi|\), one has
$S(A|B)=-S(A)$ and $I(A:B)=2S(A)$. Moreover, since the conditional states of \(B\) after any rank-one
measurement \(J_\alpha\) on \(A\) are pure, we have
$I(J_\alpha:B)=S(A)$ for $\alpha=x,y,z$. Hence
\begin{equation}
\delta
=
\frac{1}{2}
-\frac{1}{2}S(A)
+\frac{3}{2}I(A:B)
-\sum_{\alpha=x,y,z}I(J_\alpha:B)
=
\frac{1-S(A)}{2}.
\end{equation}
Since \(0\le S(A)\le1\), it follows that \(\delta\ge0\). Therefore,
\begin{equation}
\sum_{\alpha=x,y,z}H(J_\alpha|B)
\ge 2+2S(A|B)=
2-2S(A).
\label{eq:bound-pure}
\end{equation}

\begin{theorem}
Let $\rho_{ABCD}$ be an arbitrary four-partite state, where $A$ is a spin-$1/2$ system and $B, C, D$ are three quantum memories.
For the three angular-momentum measurements \(J_x\), \(J_y\), and \(J_z\)
performed on system \(A\), we have
\begin{equation}
\begin{aligned}
&H(J_x|B)+H(J_y|C)+H(J_z|D)  \\
&\quad \geq
\frac{3}{2}
+
\max\left\{0,{\delta}_{BCD}\right\},
\end{aligned}
\label{eq:three-memory-bound}
\end{equation}
where
\begin{equation}
{\delta}_{BCD}
=
\frac{1}{2}
+S(A)
-
\left[
I(J_x:B)+I(J_y:C)+I(J_z:D)
\right],
\label{eq:delta-three-memory}
\end{equation}
Here \(S(A)=S(\rho_A)\), \(I(J_x:B)\), \(I(J_y:C)\) and \(I(J_z:D)\) denote the Holevo information between the corresponding measurement outcomes and quantum memories.
\end{theorem}

{\textit{Proof.}} Note that
\begin{align}
&H(J_x|B)+H(J_y|C)+H(J_z|D) \nonumber\\
&=
H(J_x)+H(J_y)+H(J_z) \nonumber\\
&\quad -
\left[
I(J_x:B)+I(J_y:C)+I(J_z:D)
\right].
\label{eq:three-memory-identity}
\end{align}
Substituting~\eqref{eq:pauli-three} into~\eqref{eq:three-memory-identity}, we obtain
\begin{align}
&H(J_x|B)+H(J_y|C)+H(J_z|D) \nonumber\\
&\geq
2+S(A)
-
\left[
I(J_x:B)+I(J_y:C)+I(J_z:D)
\right].
\label{eq:first-three-memory-bound}
\end{align}

On the other hand, for two mutually unbiased Pauli measurements \(J_\alpha\) and \(J_\beta\), and for two arbitrary quantum memories \(M\) and \(N\), the two-memory entropic uncertainty relation gives~\cite{renes2009conjectured,berta2010uncertainty}
\begin{equation}
H(J_\alpha|M)+H(J_\beta|N)\geq 1,
\qquad \alpha\neq\beta .
\label{eq:two-memory-pairwise}
\end{equation}
Applying~\eqref{eq:two-memory-pairwise} to the three pairs
\((J_x,J_y)\), \((J_y,J_z)\), and \((J_z,J_x)\), with the corresponding memories \((B,C)\), \((C,D)\), and \((D,B)\), respectively, we have
\begin{equation}
H(J_x|B)+H(J_y|C)+H(J_z|D)
\geq
\frac{3}{2}.
\label{eq:basic-three-memory-bound}
\end{equation}
Combining~\eqref{eq:first-three-memory-bound} and~\eqref{eq:basic-three-memory-bound}, we obtain
\begin{align}
&H(J_x|B)+H(J_y|C)+H(J_z|D) \nonumber\\
&\geq
\frac{3}{2}
+
\max\left\{0,{\delta}_{BCD}\right\},
\end{align}
where ${\delta}_{BCD}=\frac{1}{2}+S(A)-I(J_x:B)-I(J_y:C)-I(J_z:D)
$. This proves~\eqref{eq:three-memory-bound}. $\Box$

\section{Comparison with previous multipartite QMA-EURs}\label{sec:comparison}

In this section, we compare our uncertainty relations with several closely related QMA-EURs in Refs.~\cite{wu2022tighter,zhang2023entropic,XU2025130570,Zhang2026Tighter}. These works provide general uncertainty relations for multiple measurements in the presence of quantum memories. In contrast, the present work focuses on the three angular-momentum measurements \(J_x, J_y, J_z\) in a spin-\(1/2\) system.

For convenience, we denote
\begin{equation}
\mathcal{I}_B
=
\sum_{\alpha=x,y,z} I(J_\alpha:B),
\end{equation}
and
\begin{equation}
\mathcal{I}_{\Sigma}
=
I(J_x:B)+I(J_y:C)+I(J_z:D).
\end{equation}
For any qubit state \(\rho_A\), one has
\begin{equation}
S(A)+2\operatorname{Tr}(\rho_A^2)-2\geq0.
\label{eq:entropy-purity-ineq}
\end{equation}
Indeed, if the eigenvalues of \(\rho_A\) are \(\lambda\) and
\(1-\lambda\), then this inequality is equivalent to
\[
h_2(\lambda)\geq 4\lambda(1-\lambda),
\]
which holds for \(0\leq\lambda\leq1\). Here \(h_2(x)=-x\log_2 x-(1-x)\log_2(1-x)\) is the binary entropy function. The proof is given in the Appendix~\ref{sec:proof-entropy-purity-ineq}.

\subsection{Comparison with Ref.~\cite{wu2022tighter}}

We first compare Eq.~\eqref{eq:three-memory-bound} with the multipartite QMA-EUR in Ref.~\cite{wu2022tighter}.
For the three Pauli measurements \(J_x, J_y, J_z\), the corresponding bound in Ref.~\cite{wu2022tighter} is given by
\begin{equation}
H(J_x|B)+H(J_y|C)+H(J_z|D)
\geq
\frac{3}{2}
+
\max\{0,\hat{\delta}\},
\label{eq:wu-three-pauli-bound}
\end{equation}
where
\begin{equation}
\hat{\delta}
=
\frac{3}{2}
+
3S(A)
-
H(J_x)-H(J_y)-H(J_z)
-
\mathcal{I}_{\Sigma}.
\end{equation}
On the other hand, the correction term in Eq.~\eqref{eq:three-memory-bound} is
\begin{equation}
\delta_{BCD}
=
\frac{1}{2}
+
S(A)
-
\mathcal{I}_{\Sigma}.
\end{equation}
Thus
\begin{align}
\delta_{BCD}-\hat{\delta}
&=
H(J_x)+H(J_y)+H(J_z)-1-2S(A).
\end{align}
Using Eq.~\eqref{eq:pauli-three}, we obtain
$\delta_{BCD}-\hat{\delta}
\geq
1-S(A)
\geq0$.
Therefore,
$\max\{0,\delta_{BCD}\}
\geq
\max\{0,\hat{\delta}\}$. Consequently, in the three-Pauli-measurement case, our distributed-memory bound in Eq.~\eqref{eq:three-memory-bound} is not weaker than the corresponding bound obtained from Ref.~\cite{wu2022tighter}.

This comparison shows that the improvement over the corresponding bound
in Ref.~\cite{wu2022tighter} comes from the use of the state-dependent
three-Pauli uncertainty relation in Eq.~\eqref{eq:pauli-three}. In
contrast, Ref.~\cite{wu2022tighter} gives a general multipartite QMA-EUR
for multiple measurements, while the present bound exploits the special
qubit structure of the three Pauli measurements.

\subsection{Comparison with Refs.~\cite{zhang2023entropic,XU2025130570}}
In this comparison, we consider only the tightest corresponding lower
bounds in Refs.~\cite{zhang2023entropic,XU2025130570}. In the present
three-Pauli-measurement setting, the tightest bounds obtained from these
two references take the same form. We first specialize their results to
the single-memory case by taking \(m=3\) and \(n=1\). For the three Pauli
measurements \(J_x,J_y,J_z\), this common tightest single-memory bound
is given by
\begin{equation}
\sum_{\alpha=x,y,z}H(J_\alpha|B)
\geq
\frac{3}{2}[1+S(A|B)]
+
\max\{0,\bar{\delta}\},
\label{eq:xu-single-memory-bound}
\end{equation}
where
\begin{equation}
\bar{\delta}
=
\frac{3}{2}I(A:B)-\mathcal{I}_B.
\end{equation}
Comparing with the correction term \(\delta\) in Eq.~\eqref{eq:main-bound}, we have
\begin{equation}
\delta-\bar{\delta}
=
\frac{1-S(A)}{2}
\geq0.
\end{equation}
Consequently,
$\max\{0,\delta\}
\geq
\max\{0,\bar{\delta}\}$. Thus, for the three Pauli angular-momentum measurements, our single-memory bound in Eq.~\eqref{eq:main-bound} is not weaker than the corresponding single-memory bound obtained from Refs.~\cite{zhang2023entropic,XU2025130570}.

For the distributed-memory case, we take $m=n=3$
and assign \(J_x, J_y, J_z\) to the three memories \(B, C, D\), respectively. Then the bound in Refs.~\cite{zhang2023entropic,XU2025130570} is given by
\begin{equation}
H(J_x|B)+H(J_y|C)+H(J_z|D)
\geq
\frac{3}{2}
+
\max\{0,\bar{\eta}\},
\label{eq:xu-three-memory-bound}
\end{equation}
where
\begin{equation}
\bar{\eta}
=
\frac{3}{2}S(A)
-
\mathcal{I}_{\Sigma}.
\end{equation}
Since
\begin{equation}
\delta_{BCD}
=
\frac{1}{2}
+
S(A)
-
\mathcal{I}_{\Sigma},
\end{equation}
we obtain
\begin{equation}
\delta_{BCD}-\bar{\eta}
=
\frac{1-S(A)}{2}
\geq0.
\end{equation}
Therefore,
$\max\{0,\delta_{BCD}\}
\geq
\max\{0,\bar{\eta}\}$.
Hence, in the three-Pauli-measurement case, our distributed-memory bound in Eq.~\eqref{eq:three-memory-bound} is not weaker than the corresponding distributed-memory bound obtained from Refs.~\cite{zhang2023entropic,XU2025130570}.

\subsection{Comparison with Ref.~\cite{Zhang2026Tighter}}

Finally, we compare our bounds with those obtained in Ref.~\cite{Zhang2026Tighter}, where QMA-EURs were derived for complete sets of mutually unbiased bases. For a spin-\(1/2\) system, the three Pauli measurements form a complete set of mutually unbiased bases with \(d=2\).
For the single-memory case, the corresponding lower bound in Ref.~\cite{Zhang2026Tighter} is given by
\begin{equation}
\sum_{\alpha=x,y,z}H(J_\alpha|B)
\geq
\frac{3}{2}[1+S(A|B)]
+
\max\{0,\tilde{\delta}\},
\label{eq:zhang38-single-memory-bound}
\end{equation}
where
\begin{equation}
\tilde{\delta}
=
\frac{5}{2}
-
2\operatorname{Tr}(\rho_A^2)
-
\frac{3}{2}S(A)
+
\frac{3}{2}I(A:B)
-
\mathcal{I}_B.
\end{equation}
By comparing this term with \(\delta\), we have
\begin{equation}
\delta-\tilde{\delta}
=
S(A)+2\operatorname{Tr}(\rho_A^2)-2.
\end{equation}
Using Eq.~\eqref{eq:entropy-purity-ineq}, we obtain
$\delta\geq \tilde{\delta}$.
Therefore,
$\max\{0,\delta\}
\geq
\max\{0,\tilde{\delta}\}$.
Thus, the single-memory bound in Eq.~\eqref{eq:main-bound} is not weaker than the corresponding bound in Ref.~\cite{Zhang2026Tighter}.

For the distributed-memory case, the bound in Ref.~\cite{Zhang2026Tighter} reduces to
\begin{equation}
H(J_x|B)+H(J_y|C)+H(J_z|D)
\geq
\frac{3}{2}
+
\max\{0,\tilde{\eta}\},
\label{eq:zhang38-three-memory-bound}
\end{equation}
where
\begin{equation}
\tilde{\eta}
=
\frac{5}{2}
-
2\operatorname{Tr}(\rho_A^2)
-
\mathcal{I}_{\Sigma}.
\end{equation}
On the other hand,
\begin{equation}
\delta_{BCD}
=
\frac{1}{2}
+
S(A)
-
\mathcal{I}_{\Sigma}.
\end{equation}
Hence
\begin{equation}
\delta_{BCD}-\tilde{\eta}
=
S(A)+2\operatorname{Tr}(\rho_A^2)-2.
\end{equation}
Again, by Eq.~\eqref{eq:entropy-purity-ineq}, one has
$\delta_{BCD}\geq \tilde{\eta}$.
Consequently,
$\max\{0,\delta_{BCD}\}
\geq
\max\{0,\tilde{\eta}\}$.
Therefore, the distributed-memory bound in Eq.~\eqref{eq:three-memory-bound} is not weaker than the corresponding bound in Ref.~\cite{Zhang2026Tighter}.

The above comparisons show that our results can be viewed as Pauli-measurement-specific refinements of general multipartite QMA-EURs. The bounds in Refs.~\cite{wu2022tighter,zhang2023entropic,XU2025130570,Zhang2026Tighter} apply to broad multipartite or complete sets of mutually unbiased bases settings, while the present results exploit the special qubit structure of the three Pauli angular-momentum measurements. This leads to lower bounds that are not weaker than the corresponding
previous bounds in both the single-memory and distributed-memory scenarios.
For clarity, we summarize in Table~\ref{tab:comparison-differences}
the differences between the correction terms in our bounds and those
in the related bounds.
\begin{table}[t]
\centering
\caption{
Differences between the correction terms of the present bounds
and the tightest corresponding correction terms in related works.
}
\label{tab:comparison-differences}
\renewcommand{\arraystretch}{1.35}
\begin{tabular}{ccc}
\hline
Reference
& Single memory
& Three memories \\
\hline

Ref.~\cite{wu2022tighter}
& Not applicable
& \(\displaystyle
\sum_{\alpha=x,y,z}H(J_\alpha)-1-2S(A)
\) \\

Refs.~\cite{zhang2023entropic,XU2025130570}
& \(\displaystyle
\frac{1-S(A)}{2}
\)
& \(\displaystyle
\frac{1-S(A)}{2}
\) \\

Ref.~\cite{Zhang2026Tighter}
& \(\displaystyle
S(A)+2\operatorname{Tr}(\rho_A^2)-2
\)
& \(\displaystyle
S(A)+2\operatorname{Tr}(\rho_A^2)-2
\) \\

\hline
\end{tabular}
\end{table}
\section{Examples}\label{sec:examples}

In this section, we verify the two uncertainty relations derived above.
We first consider the case of a single quantum memory \(B\), corresponding to inequality~\eqref{eq:main-bound}.
We then consider the case of three different quantum memories \(B, C, D\), corresponding to inequality~\eqref{eq:three-memory-bound}.
Finally, we generate random multi-qubit states and numerically verify these uncertainty relations.

\subsection{A single quantum memory}
Consider a generalized Bell state
\begin{equation}
|\psi_\alpha\rangle_{AB}
=
\sqrt{\alpha}|00\rangle
+
\sqrt{1-\alpha}|11\rangle,
\qquad 0\leq\alpha\leq1.
\end{equation}
The reduced state of $A$ is
\begin{equation}
\rho_A
=
\alpha|0\rangle\langle0|
+
(1-\alpha)|1\rangle\langle1|.
\end{equation}
Thus,
\begin{equation}
S(A)=h_2(\alpha),
\qquad
S(A|B)=-h_2(\alpha).
\end{equation}
In particular, $\rho_A$ is not maximally mixed
when $\alpha\neq1/2$.

Since the joint state is pure, the conditional
states of $B$ after rank-one projective
measurements on $A$ are pure. Hence,
\begin{equation}
I(J_x:B)=I(J_y:B)=I(J_z:B)=h_2(\alpha).
\end{equation}
Moreover,
\begin{equation}
H(J_x)=H(J_y)=1,
\qquad
H(J_z)=h_2(\alpha).
\end{equation}
It follows that
\begin{align}
H(J_x|B)&=1-h_2(\alpha),\nonumber\\
H(J_y|B)&=1-h_2(\alpha),\nonumber\\
H(J_z|B)&=0.
\end{align}
Therefore, the total conditional uncertainty is
\begin{equation}
\sum_{k=x,y,z}H(J_k|B)
=
2-2h_2(\alpha).
\label{eq:bell-alpha-lhs}
\end{equation}

For this pure state,
$I(A:B)=2h_2(\alpha)$. The correction term
in Eq.~\eqref{eq:main-bound} becomes
\begin{align}
\delta
&=
\frac12-\frac12S(A)
+\frac32I(A:B)-\mathcal I_B
\nonumber\\
&=
\frac{1-h_2(\alpha)}{2}
\geq0.
\end{align}
Consequently, our lower bound is
\begin{align}
L_{\mathrm{ours}}^{(1)}
&=
\frac32[1+S(A|B)]
+\max\{0,\delta\}
\nonumber\\
&=
2-2h_2(\alpha),
\end{align}
which coincides with
Eq.~\eqref{eq:bell-alpha-lhs}.

For Eq.~\eqref{eq:xu-single-memory-bound},
the correction term is
\begin{equation}
\bar{\delta}
=
\frac32 I(A:B)-\mathcal I_B=0.
\end{equation}
Thus, its lower bound is
\begin{equation}
L_{\mathrm{Xu}}^{(1)}
=
\frac32[1-h_2(\alpha)].
\end{equation}
The difference is
\begin{equation}
L_{\mathrm{ours}}^{(1)}
-
L_{\mathrm{Xu}}^{(1)}
=
\frac{1-h_2(\alpha)}{2}.
\end{equation}

For Eq.~\eqref{eq:zhang38-single-memory-bound},
we use
\begin{equation}
\operatorname{Tr}(\rho_A^2)
=
\alpha^2+(1-\alpha)^2.
\end{equation}
The corresponding correction term reduces to
\begin{equation}
\tilde{\delta}
=
\frac12+4\alpha(1-\alpha)
-\frac32h_2(\alpha).
\end{equation}
Therefore,
\begin{align}
L_{\mathrm{Zhang}}^{(1)}
&=
\frac32[1-h_2(\alpha)]
\nonumber\\
&\quad+
\max\left\{
0,\frac12+4\alpha(1-\alpha)
-\frac32h_2(\alpha)
\right\}.
\end{align}
Since
\begin{equation}
\delta-\tilde{\delta}
=
h_2(\alpha)-4\alpha(1-\alpha),
\end{equation}
we obtain
\begin{align}
&L_{\mathrm{ours}}^{(1)}
-L_{\mathrm{Zhang}}^{(1)}
\nonumber\\
&=
\min\left\{
\frac{1-h_2(\alpha)}{2},
h_2(\alpha)-4\alpha(1-\alpha)
\right\}.
\end{align}

By the inequality
$h_2(\alpha)\geq4\alpha(1-\alpha)$,
both differences are nonnegative.
Furthermore, for $0<\alpha<1$ with
$\alpha\neq1/2$, both differences are
strictly positive.

\begin{figure}[t]
\centering
\includegraphics[width=\columnwidth]
{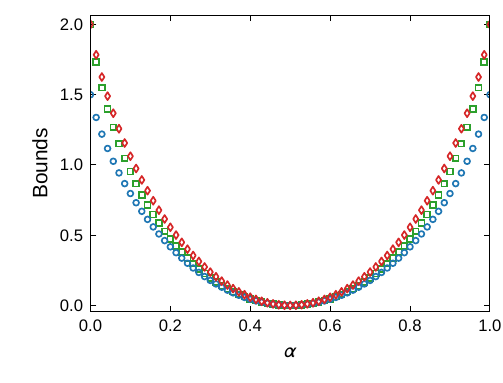}
\caption{
Comparison of the lower bounds for the
generalized Bell state
$|\psi_\alpha\rangle_{AB}$.
The red diamonds denote our lower bound
in Eq.~\eqref{eq:main-bound},
which coincides with the exact total
conditional uncertainty.
The blue circles denote the common
tightest bound from
Refs.~\cite{zhang2023entropic,XU2025130570},
given in Eq.~\eqref{eq:xu-single-memory-bound}.
The green squares denote the bound from
Ref.~\cite{Zhang2026Tighter},
given in Eq.~\eqref{eq:zhang38-single-memory-bound}.
}
\label{fig:bell-alpha-comparison}
\end{figure}

The corresponding lower bounds are
illustrated in Fig.~\ref{fig:bell-alpha-comparison}.
Our bound coincides with the exact total
conditional uncertainty for all
$0\leq\alpha\leq1$ and is strictly tighter
than the corresponding bounds in
Eqs.~\eqref{eq:xu-single-memory-bound}
and~\eqref{eq:zhang38-single-memory-bound}
for $0<\alpha<1$ with $\alpha\neq1/2$.

\subsection{Three quantum memories}

We further consider the generalized four-qubit
GHZ state
\begin{equation}
|\mathrm{GHZ}_4(\alpha)\rangle_{ABCD}
=
\sqrt{\alpha}|0000\rangle
+
\sqrt{1-\alpha}|1111\rangle,
\ 0\leq\alpha\leq1.
\end{equation}
The reduced state of $A$ is
\begin{equation}
\rho_A
=
\alpha|0\rangle\langle0|
+
(1-\alpha)|1\rangle\langle1|.
\end{equation}
Consequently,
\begin{equation}
S(A)=h_2(\alpha),
\qquad
\operatorname{Tr}(\rho_A^2)
=
\alpha^2+(1-\alpha)^2.
\end{equation}
For $\alpha\neq1/2$, the reduced state
of $A$ is not maximally mixed.

For each individual memory $M=B,C,D$,
the reduced state of $AM$ is
\begin{equation}
\rho_{AM}
=
\alpha|00\rangle\langle00|
+
(1-\alpha)|11\rangle\langle11|.
\end{equation}
The conditional states of $B$ after
the $J_x$ measurement satisfy
\begin{equation}
\rho_{B|x+}=\rho_{B|x-}=\rho_B.
\end{equation}
Similarly,
\begin{equation}
\rho_{C|y+}=\rho_{C|y-}=\rho_C.
\end{equation}
Hence,
\begin{equation}
I(J_x:B)=I(J_y:C)=0,
\end{equation}
and
\begin{equation}
H(J_x|B)=H(J_y|C)=1.
\end{equation}

For the $J_z$ measurement, the
conditional states of memory $D$ are
\begin{equation}
\rho_{D|z+}=|0\rangle\langle0|,
\qquad
\rho_{D|z-}=|1\rangle\langle1|,
\end{equation}
with probabilities $\alpha$ and
$1-\alpha$, respectively.
Therefore,
\begin{equation}
I(J_z:D)=h_2(\alpha),
\qquad
H(J_z|D)=0.
\end{equation}
The total conditional uncertainty is
\begin{equation}
H(J_x|B)+H(J_y|C)+H(J_z|D)=2.
\label{eq:ghz-alpha-lhs}
\end{equation}

The correction term in our distributed-memory
bound is
\begin{align}
\delta_{BCD}
&=
\frac12+S(A)-\mathcal I_\Sigma
\nonumber\\
&=
\frac12+h_2(\alpha)-h_2(\alpha)
\nonumber\\
&=\frac12.
\end{align}
Thus,
\begin{equation}
L_{\mathrm{ours}}^{(3)}
=
\frac32+\max\{0,\delta_{BCD}\}
=2,
\end{equation}
which coincides with
Eq.~\eqref{eq:ghz-alpha-lhs}.

For Eq.~\eqref{eq:wu-three-pauli-bound},
since
\begin{equation}
H(J_x)+H(J_y)+H(J_z)
=
2+h_2(\alpha),
\end{equation}
the correction term is
\begin{align}
\hat{\delta}
&=
\frac32+3S(A)
-\sum_{k=x,y,z}H(J_k)
-\mathcal I_\Sigma
\nonumber\\
&=
h_2(\alpha)-\frac12.
\end{align}
The corresponding lower bound is
\begin{equation}
L_{\mathrm{Wu}}^{(3)}
=
\frac32+
\max\left\{
0,h_2(\alpha)-\frac12
\right\}.
\end{equation}
Hence,
\begin{align}
&L_{\mathrm{ours}}^{(3)}
-L_{\mathrm{Wu}}^{(3)}
\nonumber\\
&=
\min\left\{
\frac12,1-h_2(\alpha)
\right\}.
\end{align}

For Eq.~\eqref{eq:xu-three-memory-bound},
the correction term is
\begin{equation}
\bar{\eta}
=
\frac32S(A)-\mathcal I_\Sigma
=
\frac12h_2(\alpha).
\end{equation}
Therefore,
\begin{equation}
L_{\mathrm{Xu}}^{(3)}
=
\frac32+\frac12h_2(\alpha),
\end{equation}
and
\begin{equation}
L_{\mathrm{ours}}^{(3)}
-L_{\mathrm{Xu}}^{(3)}
=
\frac{1-h_2(\alpha)}{2}.
\end{equation}

Finally, for
Eq.~\eqref{eq:zhang38-three-memory-bound},
the correction term becomes
\begin{align}
\tilde{\eta}
&=
\frac52
-2\operatorname{Tr}(\rho_A^2)
-\mathcal I_\Sigma
\nonumber\\
&=
\frac12+4\alpha(1-\alpha)
-h_2(\alpha).
\end{align}
Thus,
\begin{align}
L_{\mathrm{Zhang}}^{(3)}
&=
\frac32+
\max\left\{
0,\frac12+4\alpha(1-\alpha)
-h_2(\alpha)
\right\}.
\end{align}
Since
\begin{equation}
\delta_{BCD}-\tilde{\eta}
=
h_2(\alpha)-4\alpha(1-\alpha),
\end{equation}
we have
\begin{align}
&L_{\mathrm{ours}}^{(3)}
-L_{\mathrm{Zhang}}^{(3)}
\nonumber\\
&=
\min\left\{
\frac12,
h_2(\alpha)-4\alpha(1-\alpha)
\right\}.
\end{align}

Using
$h_2(\alpha)\geq4\alpha(1-\alpha)$,
we conclude that our lower bound is
not weaker than any of the three
corresponding bounds for
$0\leq\alpha\leq1$.
Moreover, for $0<\alpha<1$ with
$\alpha\neq1/2$, all three differences
are strictly positive.

\begin{figure}[t]
\centering
\includegraphics[width=\columnwidth]
{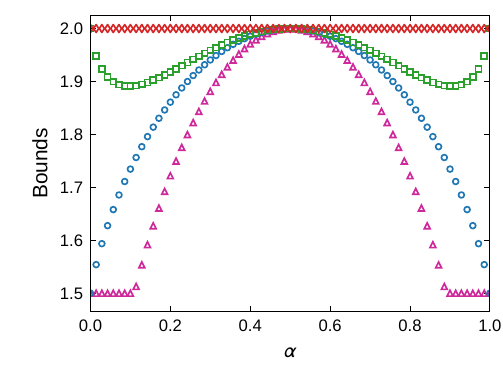}
\caption{
Comparison of the lower bounds for the
generalized four-qubit GHZ state
$|\mathrm{GHZ}_4(\alpha)\rangle_{ABCD}$.
The red diamonds denote our lower bound
in Eq.~\eqref{eq:three-memory-bound},
which coincides with the exact total
conditional uncertainty.
The blue circles denote the common
tightest bound from
Refs.~\cite{zhang2023entropic,XU2025130570},
given in Eq.~\eqref{eq:xu-three-memory-bound}.
The green squares denote the bound from
Ref.~\cite{Zhang2026Tighter},
given in Eq.~\eqref{eq:zhang38-three-memory-bound}.
The magenta triangles denote the bound
from Ref.~\cite{wu2022tighter},
given in Eq.~\eqref{eq:wu-three-pauli-bound}.
}
\label{fig:ghz-alpha-comparison}
\end{figure}

As shown in
Fig.~\ref{fig:ghz-alpha-comparison},
our distributed-memory bound coincides
with the exact total conditional
uncertainty throughout the entire
parameter range.
Furthermore, it is strictly tighter than
the bounds in
Eqs.~\eqref{eq:wu-three-pauli-bound},
\eqref{eq:xu-three-memory-bound},
and~\eqref{eq:zhang38-three-memory-bound}
for $0<\alpha<1$ with $\alpha\neq1/2$.

\subsection{Random states for numerical verification}
To further illustrate the uncertainty relations~\eqref{eq:main-bound} and~\eqref{eq:three-memory-bound}, especially to compare them with the lower bounds in Refs.~\cite{wu2022tighter,zhang2023entropic,XU2025130570,Zhang2026Tighter},
we generate random \(n\)-qubit states in the following spectral form
\begin{equation}
\rho
=
\sum_{k=1}^{2^n}p_k|\psi_k\ra\la\psi_k|,
\end{equation}
where \(p_k\) and \(|\psi_k\ra\) are the eigenvalues and eigenvectors of \(\rho\), respectively.

The probability distribution \(\{p_k\}_{k=1}^{2^n}\) is generated as follows. First, we generate a sequence of positive random numbers \(q_k\) by
\begin{equation}
q_1=f(0,1),
~~
q_{k+1}=f(0,1)q_k,
~~ k=1,2,\ldots,2^n-1,
\end{equation}
where \(f(0,1)\) denotes a uniformly distributed random number on the interval \([0,1]\). The normalized probabilities are then defined by
\begin{equation}
p_k=\frac{q_k}{\sum_{j=1}^{2^n}q_j},
~~ k=1,2,\ldots,2^n.
\end{equation}

To construct the corresponding eigenvectors, we generate a real matrix \(R\) of order \(2^n\) whose entries are independently drawn from the uniform distribution \(f(-1,1)\) on \([-1,1]\). Let \(D\), \(U\) and \(L\) denote the diagonal, strictly upper triangular and strictly lower triangular parts of \(R\), respectively. We then have the following random Hermitian matrix,
\begin{equation}
\widetilde{R}=D+(U^{\mathsf{T}}+U)
+\mathrm{i}(L^{\mathsf{T}}-L),
\end{equation}
where \(\mathrm{i}=\sqrt{-1}\) is the imaginary unit. Diagonalizing $\widetilde{R}$ yields \(2^n\) orthonormal eigenvectors, which are used as \(\{|\psi_k\ra\}_{k=1}^{2^n}\) in the construction of \(\rho\).

\begin{figure}[t]
\centering
\subfigure[Random $10^3$ two-qubit states]{
\includegraphics[width=0.225\textwidth]{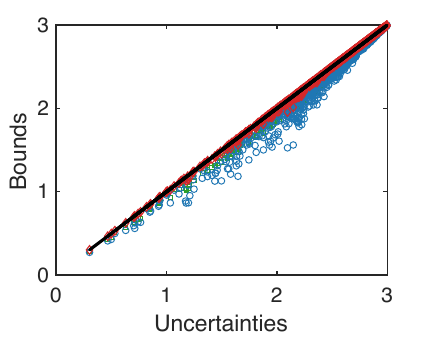}
\label{fig:random-states-theorem1}
}
\hfill
\subfigure[Random $10^3$ four-qubit states]{
\includegraphics[width=0.225\textwidth]{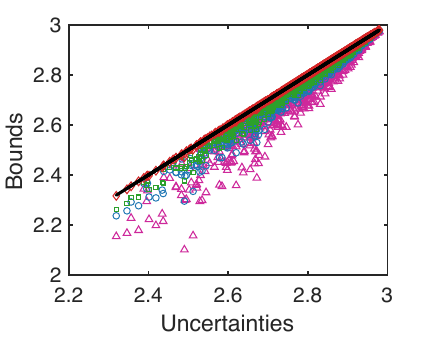}
\label{fig:random-states-theorem2}
}
\caption{Numerical verification with \(10^3\) randomly generated quantum
states. The black dots denote the left-hand sides of the corresponding
uncertainty relations. The red diamonds denote the lower bounds in~\eqref{eq:main-bound} and~\eqref{eq:three-memory-bound}. The blue circles
denote the tightest corresponding lower bounds in
Refs.~\cite{zhang2023entropic,XU2025130570}. The green squares denote the
lower bounds in Ref.~\cite{Zhang2026Tighter}. The magenta triangles in
panel (b) denote the lower bound in Ref.~\cite{wu2022tighter}.
(a) Comparison of the lower bound in~\eqref{eq:main-bound} with the
bounds in~\eqref{eq:xu-single-memory-bound} and
\eqref{eq:zhang38-single-memory-bound}. (b) Comparison of the lower
bound in~\eqref{eq:three-memory-bound} with the bounds in
\eqref{eq:wu-three-pauli-bound},~\eqref{eq:xu-three-memory-bound}, and
\eqref{eq:zhang38-three-memory-bound}.}
\label{fig:random-states}
\end{figure}

In the numerical verification, we generate \(10^3\) random quantum states independently.
For~\eqref{eq:main-bound}, we take \(n=2\), so that the random states act on
\(\mathcal{H}_A\otimes\mathcal{H}_B=\mathbb{C}^2\otimes\mathbb{C}^2\).
For~\eqref{eq:three-memory-bound}, we take \(n=4\), so that the random states act on $\mathcal{H}_A\otimes\mathcal{H}_B\otimes\mathcal{H}_C\otimes\mathcal{H}_D
=(\mathbb{C}^2)^{\otimes4}$.
For each generated state, we compute the left-hand side and the lower bound of the corresponding uncertainty relations.
In Fig.~\ref{fig:random-states}, we compare the lower bounds in~\eqref{eq:main-bound} and~\eqref{eq:three-memory-bound} with the corresponding lower bounds in Refs.~\cite{wu2022tighter,zhang2023entropic,XU2025130570,Zhang2026Tighter}. The numerical results support that the proposed bounds are no weaker
than the corresponding existing bounds for generic mixed states.

\section{Conclusion}\label{sec:conclusion}

We have investigated entropic uncertainty relations satisfied by the
three angular-momentum operators \(J_x\), \(J_y\), and \(J_z\) in a
spin-\(1/2\) system in the presence of quantum memories. For the case
of a single quantum memory \(B\), we derived an improved lower bound
for the total conditional uncertainty
\(\sum_{\alpha=x,y,z}H(J_\alpha|B)\). We further extended the analysis
to a distributed-memory scenario, where the three measurement outcomes
are conditioned on three distinct quantum memories \(B\), \(C\), and
\(D\), and obtained a lower bound for
\(H(J_x|B)+H(J_y|C)+H(J_z|D)\).

We also compared the proposed bounds with several closely related
multipartite QMA-EURs in
Refs.~\cite{wu2022tighter,zhang2023entropic,XU2025130570,Zhang2026Tighter}.
The comparison shows that, in the three-Pauli-measurement setting, the
correction terms in our bounds are not smaller than those in the
corresponding previous bounds. Hence, the proposed lower bounds are not
weaker than the corresponding existing ones. Several examples,
including the generalized Bell state and the generalized GHZ state, were analyzed to
illustrate the tightness and validity of the proposed bounds. In
addition, numerical tests with randomly generated two-qubit and
four-qubit states were carried out to verify the two uncertainty
relations. The numerical results show that the derived bounds are valid
for generic mixed states and are not weaker than the corresponding
bounds in the existing literatures.

It would be natural to extend the present results from spin-\(1/2\)
systems to higher-spin systems, where the angular-momentum operators
have more complicated spectra and degeneracy structures. Moreover, the
distributed-memory relations may be further generalized to more than
three measurements and to multipartite memory systems with different
correlation structures. Since entropic uncertainty relations with
quantum memories are closely related to quantum correlations, the
present results may also be useful in entanglement detection, quantum
steering, and quantum-information protocols involving memory-assisted
measurements.

\bigskip
\noindent{\bf Acknowledgments}\, \,
This work is supported by the National Natural Science Foundation of China (NSFC) (Grant Nos.~12601218,~12526648), Natural Science Foundation of Hunan Province (Grant No.~2025JJ60025), Scientific Research Project of the Education Department of Hunan Province (Grant No.~24B0298).

\bigskip
\noindent{\bf Data Availability Declarations}\, \,
No external datasets were used in this study. The numerical data were
generated according to the procedures described in the manuscript.

\bigskip
\noindent{\bf Conflict of interest}\, \,
The authors declare no conflict of interest.

\appendix

\section{Proof of Inequality~\eqref{eq:entropy-purity-ineq}} \label{sec:proof-entropy-purity-ineq}

In this appendix, we prove that
\[
S(A)+2\operatorname{Tr}(\rho_A^2)-2\geq0
\]
for any qubit state \(\rho_A\). Let the eigenvalues of \(\rho_A\) be
\(\lambda\) and \(1-\lambda\), where \(0\leq\lambda\leq1\). Then
\[
S(A)=h_2(\lambda)
=
-\lambda\log_2\lambda-(1-\lambda)\log_2(1-\lambda),
\]
and
\[
\operatorname{Tr}(\rho_A^2)
=
\lambda^2+(1-\lambda)^2.
\]
Therefore,
\[
S(A)+2\operatorname{Tr}(\rho_A^2)-2
=
h_2(\lambda)-4\lambda(1-\lambda).
\]
It remains to prove
\[
h_2(\lambda)\geq4\lambda(1-\lambda),
\qquad 0\leq\lambda\leq1.
\]

Define
\[
f(\lambda)=h_2(\lambda)-4\lambda(1-\lambda).
\]
Since \(f(\lambda)=f(1-\lambda)\), it is sufficient to consider
\(0\leq\lambda\leq1/2\). Clearly,
\[
f(0)=0,\qquad f(1/2)=0.
\]
For \(0<\lambda<1/2\), we have
\[
f'(\lambda)
=
\log_2\frac{1-\lambda}{\lambda}+8\lambda-4
\]
and
\[
f''(\lambda)
=
8-\frac{1}{\ln 2}\frac{1}{\lambda(1-\lambda)}.
\]
Moreover,
\[
\frac{d}{d\lambda}f''(\lambda)
=
\frac{1-2\lambda}{\ln 2\,\lambda^2(1-\lambda)^2}>0,
\qquad 0<\lambda<1/2.
\]
Hence \(f''(\lambda)\) is strictly increasing on \((0,1/2)\).
Since
\[
\lim_{\lambda\to0^+}f''(\lambda)=-\infty,
\qquad
f''(1/2)=8-\frac{4}{\ln2}>0,
\]
there exists a unique point \(\lambda_0\in(0,1/2)\) such that
\(f''(\lambda_0)=0\). Therefore, \(f'(\lambda)\) first decreases and
then increases on \((0,1/2)\).

Furthermore,
\[
\begin{aligned}
\lim_{\lambda\to0^+}f'(\lambda)&=+\infty,\\
f'(1/4)&=\log_2 3-2<0,\\
f'(1/2)&=0.
\end{aligned}
\]
Thus \(f'(\lambda)\) is positive near \(0\), then becomes negative, and
finally increases to \(0\) at \(\lambda=1/2\). Consequently,
\(f(\lambda)\) first increases and then decreases on \([0,1/2]\). Since
\[
f(0)=f(1/2)=0,
\]
we have
\[
f(\lambda)\geq0,
\qquad 0\leq\lambda\leq1/2.
\]
By the symmetry \(f(\lambda)=f(1-\lambda)\), the same conclusion holds
for \(1/2\leq\lambda\leq1\). Hence
\[
h_2(\lambda)\geq4\lambda(1-\lambda),
\qquad 0\leq\lambda\leq1.
\]
Therefore,
\[
S(A)+2\operatorname{Tr}(\rho_A^2)-2\geq0.
\]
This proves Eq.~\eqref{eq:entropy-purity-ineq}.
\bibliographystyle{apsrev4-2}
\bibliography{qmaeur_audited_suggested}

\end{document}